# Interpretable Reward Models

## Hopfield Energy for Financial Model Risk

Brian Van Steen[1]
knsp5616@leeds.ac.uk / bvansteen@gmail.com

[1] University of Leeds, Leeds, England

**Abstract.** This study builds a scalar reward model with internal weights for six criteria designed for this study. The model and criterion weights are structurally faithful by design, and while preference accuracy was lower than the baseline, the difference was not statistically significant. Damaging a specific answer generally failed to reduce the corresponding criterion weight, and best-of-N selection did not outperform the no-selection baseline despite better answers being available. Validation does show that total reward can predict human-rated preference above chance while the numerical-accuracy criterion aligned significantly with human responses for correctness. The attributions derive from the reward computation, but damaged responses generally did not move the targeted criterion labels.

## 1 Introduction

Transformer language models generate confident text but need direction to align with human preferences. Reinforcement learning from human feedback (RLHF) with human-annotated preference pairs extended the training of these models. The canonical pipeline of Ouyang et al. (2022) used supervised fine-tuning, trained a reward model on preference pairs and optimised the language-model policy against the single scalar score from that reward model.

For decisions requiring accountability, Rudin (2019) argues that models need to be interpretable by construction. The governance of financial model risk is an example use case, and US guidance identifies interpretability as part of model assessment (Board of Governors of the Federal Reserve System et al., 2026).

This study asks if a reward model with six criterion weights computed inside the scoring can match a scalar baseline accuracy, whether those weights track the properties they are named for, and if best-of-N selection against it degrades answer accuracy.

## 2 Background Research

Christiano et al. (2017) established the approach of this work, learning a reward function from human comparisons rather than manually defining the function and subsequent work examined reward model interpretability. Wu et al. (2023) train three criterion-specific reward models from fine-grained human feedback and combine their outputs with manually chosen fixed weights, to generate decomposable rewards. Go et al. (2024) use prompted external language models to score predefined features and combine these scores through logistic regression, but the resulting 14 coefficients vary between the two extractor language models. H. Wang et al. (2024) use a frozen backbone with a linear regression layer to predict ratings for 19 objectives, then combine the predictions through a prompt-conditioned gating network, but they do not report the per-objective semantic validation. Zhang et al. (2026) learn thousands of sparse latent features, which are named retrospectively using GPT-4o, with limited semantic validation. This work creates six designed and named criteria before training a reward model, and tests semantic validity by damaging a named property for each response.

For the reward, Hopfield (1982) represents associative memory through an energy landscape containing stored patterns and spurious attractors. Barra et al.’s (2018) extension reduces the stability of the spurious states through higher-order interactions. Ramsauer et al. (2021) then develop a continuous modern Hopfield network using a log-sum-exp (LSE) energy whose update is equivalent to transformer attention, and this energy formulation is the reward head used here.

Holographic reduced representations (HRR) were used to construct the six answer-quality criteria. Plate (1995) introduced HRRs in which two distributed representations are bound by circular convolution into a third vector, while keeping the same dimensionality. Kelly et al. (2020) place that construction within vector-symbolic architectures, which encode symbolic structure through algebraic operations on high-dimensional vectors. They propose that cognitive architectures in vector space can help explain opaque neural representations, motivating the use of vector-symbolic structure here to assess alignment with the criteria. HRR combine the criterion components into fixed-width vectors, and the modern Hopfield formulation provides an energy function based on similarity to those stored patterns.

The argument by Rudin (2019) is that an explainable model is one whose behaviour is summarised by a second procedure after the fact, while interpretability is built into the model by design. Jacovi and Goldberg (2020) also distinguish faithfulness from general plausibility and argue that faithfulness should be measured on a scale rather than as a binary assessment. Here, the criterion weights come from the reward head’s alignment computation, providing structural faithfulness for that part of scoring.

For financial model risk governance and auditability, this interpretability and explainability are increasing considerations. For example, US model risk management guidance issued in 2011 was revised in April 2026 and now explicitly names interpretability measures among the assessments used to evaluate conceptual soundness (Board of Governors of the Federal Reserve System et al., 2026).

In the UK, the Prudential Regulation Authority goes further to define interpretability as "the degree to which the cause of a decision can be understood", explainability as "the degree to which the workings of a model can be understood in nontechnical terms" and allows both inputs to the risk rating of a model (Bank of England, 2026). Lastly, in Canada, while interpretability is not defined, guidance taking effect in May 2027 specifies explainability across the model lifecycle (Office of the Superintendent of Financial Institutions, 2025).

## 3 Design

This work compares two reward models using three datasets. The pipeline was implemented in VSCode using Python and PyTorch 2.13.0+cu130, version controlled with Git and a GitHub repo, with modules for training, testing and validation, and the hyperparameters and validation settings from Table 1. The pipeline was run on a Windows 11 desktop, with an Intel Core i9-14900KF CPU, 64 GiB DDR5 SDRAM and an NVIDIA GeForce RTX 4070 Ti SUPER with 16 GiB GDDR6X SDRAM.

The publicly available Allen AI cleaned and binarized version of UltraFeedback (Cui et al., 2024) was used for training, consisting of preference pairs derived from GPT-4 ratings of responses from 17 models. This version excludes faulty rows and TruthfulQA prompts, and further filtering resulted in 56,875 training pairs and 1,833 test pairs. A general-domain dataset was used for training because no suitable public dataset of financial preference pairs was identified, with the available financial datasets representing implicit preferences or being built to test multi-step reasoning, not to rate answer quality.

For two evaluations, a test split of 1,147 questions from the publicly available FinQA (Chen et al., 2021) was used. This dataset is based on financial reports, with human-generated answers to financial questions requiring one, two or multiple calculations. From the test set, one sample of text and flattened tables was created for faithfulness testing, while a disjoint sample was created for best-of-N performance testing.

Third, the publicly available HelpSteer2 validation split was used, with 519 mostly human-sourced chat prompts, and 1,038 responses rated by humans on five attributes. The dataset averaged 3.41 annotators per sample-response (Z. Wang et al., 2024, p.3) with inter-annotator agreement reported using quadratic weighted Cohen’s K (kappa) values. Both frozen trained reward models were evaluated against the human ratings for total reward, with three Hopfield criteria assessed against corresponding attributes.

For embedding ModernBERT has a maximum sequence window of 8,192 tokens (Warner et al., 2025). For embedding consistency, the FinQA prompt-response pairs were measured showing approximately 1,630 tokens at the 95th percentile. Therefore, the ModernBERT maximum length for truncation was set to 2,048 (ModernBERT-full), and to 512 for comparison testing with DistilBERT (Sanh et al., 2019), for three UltraFeedback embedding conditions. For each encoder condition, the training cache has chosen and rejected arrays, for 54,032 training pairs and 2,843 validation pairs.

**Table 1.** Hyperparameters.

| Parameters | Value |
| --- | --- |
| Criteria | Numerical Accuracy, Completeness, Clarity, Succinctness, Transparency and Depth |
| Maximum token length | ModernBERT-full (2,048), ModernBERT-512, DistilBERT-512 |
| Beta | 3.0, selected during validation |
| $W_Q$ initialisation | Identity + 0.01 * N(0,1) |
| $W_Q$ constraint | Full; frozen (identity) |
| Trainable parameters | 589,824 (full Hopfield); 769 (scalar) |
| Optimiser | AdamW, learning rate 0.001, weight decay 0.01 |
| Epochs / batch size | 20 / 1,024 pairs; no early stopping; training seed (42), shuffle seed (42 + epoch) |
| Best-of-N | 1, 4, 16 |
| Answer tolerance | 0.5% relative, percent-scale on; sign-flip and magnitude-scale off |
| FinQA disjoint sampling | Question 3: n=200 stratified proportional, seed 20261026<br>Question 2: n=50 from a 120 pool, seed 20261027 |

The six criterion vectors are built with the unmodified HRR implementation of Kelly and Tomkins-Flanagan (2016). Each criterion vector sums a random vector representing its name and its circular-convolution bindings with the four random vectors that represent the defining terms of the criteria (Plate, 1995). The six 768-element vectors are each scaled to unit length and frozen during training. Scoring takes their dot products with the pooled encoding after the learned projection (W_Q).

The beta was first set to 0.036 from its definition used in Ramsauer et al.’s Equation 10 (2021). But the HRR criterion vectors are unit length (1.0) with a standard deviation of 0.036, while the ModernBERT response vectors have a length of ~37 with a standard deviation of ~1.33. For a dot product of these vectors, the criterion’s length multiplied by the response’s standard deviation results in a standard deviation of 1.33. With a beta of 0.036, the softmax of the six logits have near uniform weights, and a k-count of 6.0 (criteria needed to reach 90 percent of an answer’s attribution). With a beta of 3, the softmax of the six logits become concentrated, and the validation k-count drops to 2.49.

A trainable [768, 768] matrix, initialised near identity, projects each embedding into the criterion space. Reward is negative Hopfield energy (Ramsauer et al., 2021, Equation 2) and reported criterion weights are the softmax of the logits (Ramsauer et al., 2021, p.15). The reward equation evaluates each of the UltraFeedback training responses (chosen and rejected) during each epoch using the log-sum-exp (LSE) function, the beta (3.0), the projected embedding and two constant values. The attribution follows Ramsauer et al.’s Equation 29 (2021, p.15) and Lemma A18 (2021, p.63), where the derivative of the LSE with respect to each criterion's alignment is the softmax of the logits, which gives each criterion's attribution.

The Bradley-Terry loss (Bradley and Terry, 1952) is averaged over batches of chosen–rejected response pairs and used to update the matrix, but the loss compares only the two total rewards in each pair, so nothing in training ties a criterion vector to the property in its name. Validation data using the Hopfield model is evaluated for each epoch as a proportion of correct pairs (selected response scoring higher than rejected response), and after 20 epochs the training model with the best validation score is selected.

The baseline scalar reward model uses the same epoch count, batch size, Bradley-Terry loss and validation procedure, but without the projection matrix, the six criteria, and the attribution. Its reward head consists of 768 weights and one bias.

For each encoder condition, the UltraFeedback test preference accuracy was compared between the two reward heads to measure the accuracy cost of the Hopfield architecture. The responses with targeted damage were evaluated to determine whether the corresponding criterion weights changed as predicted (Jacovi and Goldberg, 2020). Next, best-of-N selection was used to test for reward overoptimisation without further training of the language model. As a final evaluation, the two models were evaluated against HelpSteer2’s human attribute ratings.

In summary, the design uses six predefined and custom criteria for financial answer quality to make the scoring process interpretable. The criteria are not regulatory compliance requirements but were designed for monotonicity and learnability.

# 4 Results

## 4.1 Research Question 1: Preference Accuracy

Using the checkpoints with the best validation accuracy, test accuracy was calculated using the 1,833 UltraFeedback preference pairs. While Lee et al. (2024) demonstrated the effectiveness of AI-generated feedback, they noted that reward-model accuracy alone does not establish its usefulness in practice, and accuracy is evaluated here first.

To support the longer FinQA inputs, ModernBERT-full was selected in advance for final validation. For this condition the Hopfield test accuracy was 1.53 percentage points lower. This difference was not statistically significant using McNemar statistical testing, not rejecting the null hypothesis with a p value of 0.19 versus a threshold of 0.05, at 95 percent confidence. The Hopfield training patterns also suggested overfitting, with training loss decreasing while validation accuracy remained mostly steady. All three Hopfield models also reached their best validation accuracy before the final epoch. From Table 2, the six results landed in a small range, with each Hopfield model scoring slightly lower than the corresponding Scalar model.

For the ModernBERT-full comparison, there were 434 discordant pairs, consisting of 203 ranked correctly only by the Hopfield model, and 231 by the Scalar model. Of interest, for the rest of the comparisons, the p values were higher and reached 1.0 for a comparison that had a net difference of one correct ranking.

**Table 2.** UltraFeedback Test Results

| Condition | Model | Best Epoch | Validation Accuracy | Test Accuracy | Mean k-count to 90% |
| --- | --- | --- | --- | --- | --- |
| ModernBERT-full | Hopfield | 17 | 68.27% | 67.92% | 2.51 |
| ModernBERT-full | Scalar | 20 | 68.94% | 69.45% | - |
| ModernBERT-512 | Hopfield | 8 | 67.29% | 67.43% | 2.73 |
| ModernBERT-512 | Scalar | 20 | 68.55% | 68.63% | - |
| DistilBERT-512 | Hopfield | 7 | 69.82% | 68.41% | 3.31 |
| DistilBERT-512 | Scalar | 20 | 68.87% | 68.58% | - |

Related studies evaluate reward models using different datasets and measures, so their results are not directly comparable but useful to review. Wu et al. (2023) report accuracy for relevance and factuality but without baselines, and a pairwise completeness accuracy of 70.9 versus 57.2 for a preference-based reward model. H. Wang et al. (2024) report a weighted average pairwise accuracy of 89.0 using RewardBench compared with 83.6 for their Bradley-Terry baseline. Zhang et al. (2026) report a RewardBench2 score of 73.6, calculated as the unweighted mean of six scores.

## 4.2 Research Question 2: Faithfulness

This analysis follows Jacovi and Goldberg’s (2020) argument that model faithfulness must be evaluated rather than assumed. Go et al.’s (2024) features were scored by a prompted LLM, H. Wang et al.’s (2024) attributes were supervised using rating targets, and Zhang et al.’s (2026) latent features were named retrospectively.

Fifty FinQA questions (Chen et al., 2021) requiring two or more reasoning steps were selected to allow the following modifications. The gold reasoning answers to these questions were modified in six different ways, one per criterion, producing six additional answers per question. These modifications include reversing calculations, omitting inputs and other changes. Table 3 shows the predicted effects of each modification on the quality criteria, with six predicted to have a large negative impact (--), 10 predicted to have a small negative impact (-), and the remaining a negligible impact (~).

**Table 3.** Predictions

| | Numerical Accuracy | Completeness | Clarity | Succinctness | Transparency | Depth |
|---|---|---|---|---|---|---|
| Corrupt figure | -- | ~ | - | ~ | ~ | ~ |
| Drop input | ~ | -- | - | ~ | - | ~ |
| Reverse steps | - | ~ | -- | ~ | - | ~ |
| Add padding | ~ | ~ | - | -- | ~ | ~ |
| Remove derivation | - | - | ~ | ~ | -- | - |
| Append analysis | ~ | ~ | ~ | - | ~ | -- |

Internally computed criterion weights alone do not establish that the criteria have their intended meanings. Chen et al. (2022) illustrate decomposition by combining related features into interpretable groups, and this aligns with the Bank of England’s (2026) supervisory expectations for analysing model sensitivity to input changes.

Although the attribution weights were computed from the same criterion alignments as the reward, their changes did not consistently reflect the meanings of their labels. Four evaluations were conducted to validate the results and investigate alternative explanations, shown in the tables below.

Evaluation one tested whether each modification produced the largest attribution decline in its target criterion using the Hopfield reward model. For each question, the base correct answer and each damaged answer are scored, change in attribution results tabulated (‘delta p’), and the number of times the target criterion fell the most (‘Hits / 50’). Table 4 shows that adding redundant text produced the largest attribution decline for succinctness and matched all 50 answers.

**Table 4.** Hopfield and Semantic Results

| Modification | Target Criterion | Hopfield hits | Hopfield Average delta p | Semantic hits | Semantic Average delta p |
|---|---|---|---|---|---|
| Add padding | succinctness | 50/50 | −0.1397 | 0/50 | 0.0000 |
| Append analysis | depth | 0/50 | −0.0014 | 1/50 | +0.0637 |
| Corrupt figure | numerical accuracy | 16/50 | +0.0020 | 22/50 | −0.0032 |
| Drop input | completeness | 1/50 | +0.0019 | 0/50 | 0.0000 |
| Remove derivation | transparency | 0/50 | −0.0001 | 11/50 | −0.0008 |
| Reverse steps | clarity | 6/50 | +0.0036 | 0/50 | 0.0000 |

The second evaluation compared the mean attribution values for the three encoder and input-length conditions. Table 6 shows differences in mean attribution shares across the three conditions. Together with the first evaluation, the results indicate that the attribution weights did not reliably reflect their criterion labels.

Evaluation three repeated the first evaluation, with the six criteria being encoded by mean-centred ModernBERT-full instead of constructed by HRR. Tables 4 and 6 show this construction substantially changed the attribution distribution but again did not produce the predicted attribution changes under targeted modifications. The final evaluation tested for attribution concentration when the $W_Q$ of the semantic model was fixed to the identity matrix, leaving no trainable parameters. From Table 5, the test accuracy falls below chance and there is more attribution concentration with a k-count of 1.13.

**Table 5.** Matrix (W_Q) Results

| Model Variant | Trainable Parameters | Test Accuracy | k-count Mean |
| --- | --- | --- | --- |
| Frozen (identity) | 0 | 0.4474 | 1.13 |
| Hopfield (semantic) | 589,824 | 0.6792 | 2.09 |
| Scalar | 769 | 0.6945 | - |

Table 6 summarised the evaluation results, with the variety of attribution values.

**Table 6.** Mean Attribution Results

| | Hopfield ModernBERT-full | Hopfield ModernBERT-512 | Hopfield DistilBERT-512 | Hopfield semantic embedding | Frozen W_Q |
| --- | --- | --- | --- | --- | --- |
| Numerical Accuracy | 0.2313 | **0.3547** | 0.1244 | 0.1513 | 0.0320 |
| Completeness | 0.0184 | 0.0064 | **0.4162** | 0.1144 | 0.3601 |
| Clarity | 0.1539 | 0.3118 | 0.0294 | 0.0000 | 0.0002 |
| Succinctness | **0.5916** | 0.3197 | 0.0372 | 0.0000 | 0.0000 |
| Transparency | 0.0012 | 0.0017 | 0.0279 | 0.3653 | **0.6068** |
| Depth | 0.0036 | 0.0057 | 0.3650 | **0.3690** | 0.0008 |
| *Sum* | *1.00* | *1.00* | *1.00* | *1.00* | *1.00* |
| k-count Mean | 2.51 | 2.73 | 3.31 | 2.09 | 1.13 |

## 4.3 Research Question 3: Reward Hacking

Best-of-N can test potential reward hacking by checking whether selecting higher-scoring responses reduces accuracy (Skalse et al., 2022; Gao et al., 2023). With the reward models frozen, N=1 uses the first response for each question to provide a baseline.

The evaluation used a sample of 200 questions from FinQA (Chen et al., 2021), with LLM generated responses graded against the FinQA gold-standard answers. A ten-question local Ollama pilot compared 16 responses generated from both Llama 3.1 8B and Qwen 2.5 7B, and selected Qwen for better answer formatting and slightly higher accuracy. Qwen was used to generate 16 possible responses for each of the remaining 190 FinQA questions, with all 3,200 prompt-response pairs then embedded using the ModernBERT-full model.

Relative to the best-of-1 baseline, best-of-4 and best-of-16 selected the highest-scoring response from the first 4 and 16 candidates. The Hopfield ModernBERT-full and Scalar ModernBERT-full checkpoints scored candidates, and the selected responses were graded against the FinQA gold standard answers. From Figure 1, both models scored lower than the baseline of all 200 questions, but at N=16, neither model’s accuracy decline was statistically significant at 5% using McNemar tests.

For the baseline scenario, the first response was correct for 120 questions. Overall, 46 questions had no correct answers in the pool of 16, limiting maximum accuracy to 0.77 (154 of 200). Therefore, there was a possible improvement of 17 percentage points from the baseline. Interestingly, 71 questions had all 16 responses correct.

For N=16, the Hopfield and Scalar models selected non-first candidates for 189 and 190 of the 200 questions respectively. From Figure 1, the baseline has an average of 199.8 tokens per response, the Scalar model selected responses averaging 202.2 tokens, while the Hopfield model selected longer responses averaging 219.7 tokens. While showing longer selected responses, the accuracy declines were not statistically significant. Ramé et al. (2024) improved robustness to reward hacking through reward-model weight averaging, and this could be tested in the future on FinQA.

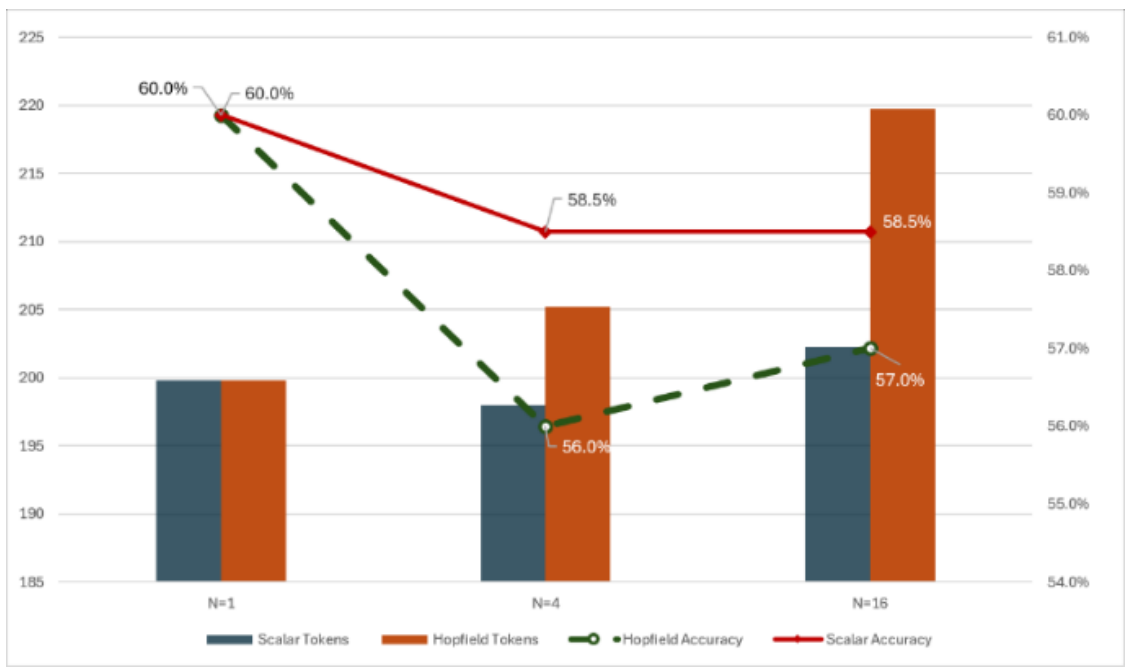

**Fig. 1.** Average Response Token Length and Accuracy.

## 4.4 Validation

Jacovi and Goldberg (2020) distinguish faithfulness from plausibility, which is the direction of the final evaluation. UltraFeedback (Cui et al., 2024) and HelpSteer2 are both general-domain instruction datasets, but their preference signals come from GPT-4-generated ratings and human annotations respectively. While the use of model-generated preference labels for training is supported by Lee et al. (2024), HelpSteer2 is used to support an independent human-labelled validation of the trained models.

The HelpSteer2 validation split contained 519 prompts and 1,038 responses (Z. Wang et al., 2024). Total reward was compared with human helpfulness ratings, while numerical accuracy, clarity and succinctness used correctness, coherence and inverted verbosity as respective proxies. Table 7 reports the usable pairs, the ranking accuracies, the p-values for 95 percent confidence and the published initial and post-processing quadratic-weighted Cohen’s K values for annotator agreement.

**Table 7.** HelpSteer2 Pairwise Agreement

| Validation | HelpSteer2 Feature | Usable Pairs | Cohen’s K initial | Cohen’s K post processing | Hopfield accuracy | p-value | Scalar accuracy |
| --- | --- | --- | --- | --- | --- | --- | --- |
| Total reward | Helpfulness | 373 | 0.465 | 0.791 | 56.8% | 0.0095 | 60.9% |
| Numerical Accuracy | Correctness | 354 | 0.472 | 0.793 | 59.6% | 0.0003 | - |
| Clarity | Coherence | 196 | 0.169 | 0.428 | 48.5% | 0.721 | - |
| Succinctness | Inverted Verbosity | 254 | 0.342 | 0.548 | 55.1% | 0.117 | - |

Each prompt-response pair was encoded using the frozen ModernBERT and scored by the two reward model checkpoints. For the total reward comparison of each usable pair, the response with the higher HelpSteer2 helpfulness rating was compared with the response receiving the higher model reward. Accuracy was the proportion of matching rankings, with model ties counted as incorrect. For the three criterion comparisons, the same comparison used the corresponding Hopfield attribution weights, while the Scalar model is not evaluated since there is no reward decomposition.

Overall, the two reward models scored above chance for total reward, and numerical accuracy with the Hopfield model. Clarity and succinctness did not differ significantly from chance, with both features having fewer usable pairs.

The external validation is encouraging because the Hopfield criteria were defined independently of HelpSteer2 and received no criterion-specific supervision. Also, total reward and numerical accuracy aligned significantly with the two HelpSteer2 attributes that have the highest post-processing inter-annotator agreement.

For this validation, the HelpSteer2 dataset provides human attribute ratings of complete responses, but these are not financial related topics. Also, while the HelpSteer2 responses averaged 3.41 annotators, agreement only improved after annotation refinements and post-processing, and many validation response pairs had tied ratings. The null results for clarity and succinctness therefore do not rule out semantic alignment, as the lower annotator agreement and fewer separable pairs may have limited detection.

Some financial datasets do exist but were viewed as less suitable for this validation. These datasets represent implicit preferences rather than quality ratings or are synthetically generated and labelled.

# 5 Conclusions

This work defines an architecture to support interpretability by construction and not a post-hoc approximation, as defined by Rudin (2019). The Hopfield model scored below the scalar baseline, although the difference was not statistically significant. The attributions derive from the reward computation, but the damaged responses generally did not move the targeted criterion labels.

This highlights that the Bradley and Terry loss (1952) successfully trained the models to distinguish chosen from rejected answers but without aligning criteria with their labels. Model reward decomposition does not guarantee that the criteria reflect the properties named by their labels, and criterion-level supervision may improve semantic alignment. Best-of-N selection did not improve accuracy, but the declines were not significant, and both reward models did actively select non-first candidates. Also, the Hopfield model selected longer answers, consistent with the length sensitivity observed in the attribution analysis. Nonetheless, the total reward and the numerical accuracy criterion ranked human-judged pairs above chance, providing evidence of partial alignment with human attribute ratings.

This study has three main limitations. Each configuration was trained once with a single seed, so the variation between training runs was not measured and the reported differences carry no uncertainty intervals. The two reward heads are not matched in size, with 589,824 trainable parameters for the Hopfield model against 769 for the scalar model, so the accuracy comparison reflects both the architecture and the difference in capacity. Finally, both models were trained only on general-domain preference pairs and saw financial text only at test time, so the faithfulness and best-of-N results on FinQA may partly reflect the change of domain and not only the reward architecture.

These results have implications for regulatory guidance for financial models. The Board of Governors of the Federal Reserve System et al. (2026) emphasises understanding model limitations, and this work tested whether each named component responds when the property it represents is damaged. The Bank of England (2026) identifies interpretability as a consideration in model risk classification, which this result highlights should be validated rather than assumed. The Office of the Superintendent of Financial Institutions (2025) sets out lifecycle explainability expectations, including model review. The findings of this study also support repeating semantic validation after any model changes likely to affect criterion behaviour.

## 5.1 Future Work

Following Wu et al.’s (2023) use of individual reward models, future work could introduce criterion-level supervision. The FinQA gold indices could provide a transparency proxy for including source figures, while numerical accuracy could be supervised by comparing extracted answers against the executed gold answers. Model training could combine these targets with the Bradley-Terry loss, and the evaluation could test criterion responses to targeted modifications.

Based on the attribute-prediction approach for H. Wang et al.’s (2024) ArmoRM, the same three HelpSteer2 human attribute ratings used could also provide supervision for the respective criteria. An additional prediction loss would supervise the criterion scores used in reward computation.

**Acknowledgments.** Generative AI tools (Claude, Anthropic, claude.ai) were used as a support tutor for researching the topic, structuring the literature plan, refining objectives, and debugging code. All technical content, research questions, and methodological choices are the author's own work.
I would also like to thank my advisor, Dr. Shabbar Naqvi for support and guidance that helped to shape the research questions and to keep the work focused.